\documentclass{article}
\PassOptionsToPackage{numbers,sort&compress}{natbib}
\usepackage[preprint]{neurips_2026}
\usepackage[T1]{fontenc}
\usepackage[utf8]{inputenc}
\usepackage{amsmath,amssymb,booktabs,tabularx,array,microtype}
\usepackage[hidelinks]{hyperref}
\usepackage{xurl}
\newcolumntype{Y}{>{\raggedright\arraybackslash}X}
\workshoptitle{AI-Native Academia (non-archival)}
\title{DecisionDiff: Versioned Change Control for\\AI-Influenced Conference Decisions}
\author{Md Manjurul Ahsan$^{1}$ \quad Nishat Sarker$^{2}$ \quad Azmine Toushik Wasi$^{3}$ \quad Shivakumar Raman$^{1}$\\
\small $^{1}$School of Industrial and Systems Engineering, University of Oklahoma\\
\small $^{2}$The University of Queensland, Australia\\
\small $^{3}$Computational Intelligence and Operations Laboratory}

\makeatletter\@ifpackageloaded{natbib}{\setcitestyle{numbers,square,sort&compress}}{}\makeatother
\begin{document}
\maketitle
\begin{abstract}
AI-use policies in peer review differ in consent, permitted assistance, disclosure, and tool access. We propose DecisionDiff, a conference-specific change-control protocol for recording which policy governed an AI-influenced review, meta-review, or program-chair action. Within an instrumented workflow, a proposal records the prior decision version, policy profile, input references, tool configuration, proposed output, human action, exact human-approved result, rationale, and downstream effects. Explicit accept, modify, reject, and defer transitions separate proposals from committed scholarly decisions. A dated audit of ICML, ICLR, and NeurIPS 2026 policies motivates portable profiles rather than a universal AI-use rule. A worked synthetic meta-review trace and a standard-library Python prototype exercise the transition semantics; all 32 deterministic conformance checks pass. These checks establish behavior only for the specified synthetic cases, not improved review quality, usability, or real-world misconduct detection. DecisionDiff cannot infer unrecorded AI use from an absent event, and hashes cannot reconstruct inputs deleted under a retention policy. Its contribution is the combination of conference policy profiles, four change types, and explicit human-resolution and dependency semantics, building on existing provenance and LLM audit-trail infrastructure.
\end{abstract}

\section{Conference policy is already plural}
The governance problem is no longer choosing between ``AI in review'' and ``no AI in review.'' ICML, ICLR, and NeurIPS 2026 define different permissions and participation mechanisms, while retaining human responsibility \citep{icml,iclr,neurips}. Table~\ref{tab:policy} is a descriptive snapshot of the cited public pages accessed on October 22, 2026, not a reconstruction of their earlier versions or a complete venue-wide compliance audit. Policy text remains authoritative; a compiled profile needs venue approval.

Different risk tolerances need not be a defect. The question is whether a particular action can be linked to its governing rule, evidence, and authorizing person. DecisionDiff addresses that question for \emph{instrumented} conference workflows. It does not claim that current platforms lack version histories, or that a ledger detects activity it never observes. The contribution is a conference-specific protocol: policy profiles, four diff types, explicit human resolutions, and dependency-aware reauthorization.

\begin{table}[t]
\caption{Selected public reviewer policies. ``Not stated'' is scoped only to the listed page. Source references contain the URLs; each row was accessed on October 22, 2026.}
\label{tab:policy}
\small
\begin{tabularx}{\linewidth}{@{}p{0.57in}YYp{0.68in}@{}}
\toprule
Venue & Permissions and human responsibility & Consent, assignment, and disclosure & Source /\newline date \\
\midrule
ICML & A prohibits LLM reviewing, with narrow incidental-tool exceptions. B permits comprehension/polishing, not delegated critique or review drafting. Reviewers remain responsible. & Authors require A or allow B; reviewers receive an actual policy. B requires privacy-compliant tools. & \citep{icml}\newline 2026-10-22 \\
ICLR & General writing assistance is allowed; reviewers remain responsible for content. & Reviewer LLM-use disclosure is mandatory. Author choice over reviewer AI use: not stated on this guide. & \citep{iclr}\newline 2026-10-22 \\
NeurIPS & Only the sanctioned experiment permits LLM use. Assistance must not replace reviewer judgment. & Author/reviewer opt-in; randomized assignment; only assisted conditions receive the OpenReview interface. & \citep{neurips}\newline 2026-10-22 \\
\bottomrule
\end{tabularx}
\end{table}

\section{DecisionDiff: proposals and committed transitions}
Let $D_v$ be a versioned decision object containing text, scores, or recommendations. A patch envelope is
\begin{equation}
\Delta=(q,d,v,P,I,M,O,H,F,J,E,A,\sigma),
\end{equation}
where $q$ is a unique patch identifier; $d,v$ identify the object and exact base version; $P$ is the versioned policy; $I$ lists versioned input references and content digests; $M$ records tool/model version, prompt digest, and execution configuration; $O$ is the proposed replacement; $H$ is the human action; $F$ is the complete human-approved replacement; $J$ is the rationale; $E$ lists downstream effects; $A$ records actor, role, and time; and $\sigma$ is patch status. Confidential content is held separately under access and retention controls. A proposal is immutable; resolutions are appended, never overwritten.

\paragraph{Transition semantics.}
After an authorized human resolves a pending or deferred proposal,
\begin{equation}
(D',v',\sigma')=\begin{cases}
(O,v+1,\mathrm{committed}), & H=\mathrm{accept},\ F=O,\\
(F,v+1,\mathrm{committed}), & H=\mathrm{modify},\ F\text{ explicitly supplied},\\
(D_v,v,\mathrm{rejected}), & H=\mathrm{reject},\\
(D_v,v,\mathrm{deferred}), & H=\mathrm{defer}.
\end{cases}
\end{equation}
Reject and defer carry no final replacement. Rejection closes that proposal; deferral preserves pending work and requires fresh checks before later commitment. Acceptance cannot silently substitute edited text. Modification retains both $O$ and $F$, so an auditor can recover the actual human override. A committed patch cannot be applied twice. Rationale is mandatory for every resolution.

Before accept or modify, the gateway checks role and object assignment, operation permission, consent, disclosure, tool restrictions, current policy/model bindings, base-version equality, and input-version availability. A changed base, policy, model, or input requires a new proposal and authorization; it cannot be silently rebased. A production commit must atomically append the event and update the materialized view, or derive that view from the log. Failed checks leave the decision unchanged and record the blocked attempt.

\paragraph{Four diff types.}
A \emph{policy-diff} changes permission, consent, disclosure, or retention rules; a \emph{model-diff} changes tool, prompt, model, or execution configuration; an \emph{evidence-diff} records new or corrected inputs; and a \emph{decision-diff} records a committed human-approved result. Changes to evidence mark dependent summaries stale and record affected object/version identifiers in $E$. This does not rewrite their text or reverse a conference decision. Publication should pause pending authorized review. New policies govern future actions; historical entries retain their original policy binding.

\section{A portable policy profile and its trust boundary}
We retain the profile structure
\begin{equation}
P=(\mathrm{role,action,data,tool,retention,consent,disclosure,override}),
\end{equation}
adding a version, effective interval, policy-source digest, and authority identifier. For example, an ICML-B profile distinguishes polishing from asking for strengths or weaknesses; a NeurIPS profile also depends on the paper--reviewer assignment \citep{icml,neurips}. Permission is checked before tool invocation and again before commitment. Human approval does not legalize a prohibited invocation. Unknown or unexpressed permissions require human policy resolution rather than default allowance.

The profile does not enforce the semantics of arbitrary prompts by itself. Correct role authentication, tool telemetry, action labeling, and complete routing through the gateway are assumptions. A misleading ``polish'' label may conceal evaluative generation. Classifying such behavior and investigating bypasses require additional evidence, not a successful schema check.

\section{Worked trace and the limits of enforcement}
Consider a \emph{synthetic} venue that permits an area chair to synthesize three reviews. This permission is hypothetical, not attributed to any audited venue. Starting from $D_0$, an assistant proposes ``Two strengths and one unresolved concern.'' The chair accepts it as $D_1$. A second proposal says ``All reviews support acceptance'' and raises the score. The chair instead commits $D_2$: ``Reviews are mixed; the missing ablation remains unresolved,'' retaining the earlier score. Table~\ref{tab:trace} follows this object through all four actions. The exact proposals, human replacements, dependencies, and reasons are included in the synthetic trace.

\begin{table}[t]
\caption{Executed synthetic trace. Rejecting an AI proposal is not rejecting the submission. Evidence invalidation changes freshness metadata, not decision text.}
\label{tab:trace}
\small
\begin{tabularx}{\linewidth}{@{}p{0.65in}p{0.65in}Y@{}}
\toprule
Event & Resolution & State and observable consequence \\
\midrule
$P_1$ & Accept & $D_0\!\to D_1$: proposed text committed exactly. \\
$P_2$ & Modify & $D_1\!\to D_2$: exact human text and score replace the proposal. \\
$P_3$ & Reject & $D_2$ unchanged; proposal closed with reason. \\
$P_4$ & Defer & $D_2$ unchanged; await rebuttal and revised review. \\
$R_2$: v1$\to$v2 & Evidence-diff & $D_2$ marked stale; attempting to accept $P_4$ is blocked. \\
$P_5$ & Accept & New current-evidence proposal produces $D_3$; stale flag clears. \\
\bottomrule
\end{tabularx}
\end{table}

An authorized-action ledger is not an unauthorized-use detector. ICML's March 18 enforcement report, corrected March 26, describes 497 desk rejections linked to 398 reciprocal reviewers; 506 reviewers were flagged overall. The affected reviews violated assigned Policy A. Detection used instructions embedded in submission PDFs and human inspection of flags, not generic AI-text detection \citep{enforcement}. DecisionDiff did not perform or validate that detection. No ledger entry can distinguish no AI use from uninstrumented AI use. A known venue transformation of a submission can itself be an evidence-diff with actor and input/output digests, but recording it does not establish its legitimacy. Allegations, supporting evidence, human findings, and appeals belong in separate access-controlled incident records.

\section{Prototype and evaluation criteria}
We implemented a standard-library Python state machine with a separate content store, JSONL events, dependency tracking, exact final-state replay, and SHA-256 chaining. All \textbf{32 deterministic conformance checks passed} under Python 3.13.5. They cover the four resolutions; missing final text or rationale; role, assignment, consent, disclosure, and tool restrictions; stale bases, inputs, policies, and models; content expiry; and ledger modification, reordering, truncation, and rewriting against a pinned checkpoint. The trace in Table~\ref{tab:trace} emits 16 events and ends at $D_3$. Independent replay of committed final-state references recovers that result. A negative-control check confirms that off-workflow AI activity and no AI activity produce indistinguishable logs when neither emits an event.

These are synthetic correctness checks, not estimates of detection accuracy or usability. No LLM, real reviews, participant study, or live platform was used. The prototype simulates trusted identities and provider declarations; it does not implement authentication, encryption, distributed transactions, or semantic policy enforcement. The accompanying source archive contains the checks, trace, content store, and checkpoint; it is not a deployed OpenReview integration.

A future workflow study should measure: unauthorized \emph{in-platform} commits relative to independently instrumented writes; exact human-override reconstruction; stale-dependency detection on seeded changes; and chair time and bypass frequency against a conventional workflow. Input reconstruction must report both accuracy on legally retained inputs and the fraction of inputs still available. Deleted inputs are unavailable, not successful reconstructions. Model-output replay is a separate, potentially nondeterministic task. No governance-effectiveness or administrative-cost result is claimed here.

\section{Due process, integrity, and positioning}
At minimum, the gateway must have trusted identity/role bindings, serialized or transactional writes, and an independently retained head digest and sequence length. Hash chaining alone cannot expose a complete rewrite or truncation if an adversary can also replace the auditor's checkpoint. Integrity checks establish consistency with that trusted checkpoint, not truth of assertions, completeness of unseen activity, or quality of human judgment.

Retention applies to every copy of confidential content, including prompts, proposals, and human replacements. Keep payloads in policy-governed storage, with access-controlled commitments and explicit expiry events in the ledger. A digest cannot recover deleted text and may reveal low-entropy content if exposed. Do not publish confidential digests indiscriminately. Sanctions require verified evidence and a contestable process, never an absent event or detector score alone.

DecisionDiff builds on, rather than invents, audit trails. W3C PROV represents entities, activities, and agents \citep{prov}. Ojewale et al. already link technical provenance to governance approvals through a tamper-evident architecture and Python implementation \citep{ojewale}. Our distinction is conference policy bindings, four diff semantics, human replacement states, and rebuttal-driven invalidation; it could be implemented as a domain profile on that infrastructure. Corpus-level AI-text estimation \citep{liang} addresses a different observational question and cannot supply per-action authorization records.

\section{Conclusion}
DecisionDiff makes \emph{recorded} AI influence inspectable through explicit proposals, human resolutions, policy versions, and evidence dependencies. The synthetic prototype tests those semantics, not whether conferences will adopt them or whether they improve decisions. The next step is a governed workflow evaluation that measures reconstruction, overhead, and bypasses without treating auditability as proof of compliance.

\end{document}